\documentclass[aps,prd,reprint,nofootinbib,amsmath,amssymb,floatfix]{revtex4-2}
\usepackage{graphicx}
\usepackage{bm}
\newcommand{\rh}{r_{\rm h}}
\newcommand{\ml}{m_{\ell}}
\begin{document}
\title{Topological Enhancement of Hawking Radiation by Grand Unified Cosmic Strings}
\author{Celio R. Muniz}
\email{celio.muniz@uece.br}
\affiliation{Faculdade de Educa\c{c}\~ao,
Ci\^encias e Letras de Iguatu,
Universidade Estadual do Cear\'a,
Av. D\'ario Rabelo, s/n, Iguatu,
Cear\'a, 63.500-000, Brazil}
\date{\today}
\begin{abstract}
A discrete gauge remnant of grand unification can modify Hawking radiation even when the gravitational effects of the associated cosmic string are negligible. We consider a Schwarzschild black hole threaded by an Abelian $\mathrm{Spin}(10)$ cosmic string. Symmetry breaking by a $\mathbf{126}$ Higgs field preserves matter parity and fixes the neutrino Wilson phase around the string to $-1$. For a physically regularized thin flux tube, this holonomy gives rise to an exceptional angular channel with $|k|=1/2$. In the massless limit, the corresponding greybody factor becomes linear rather than quadratic in frequency at low energies. This change persists in the limit of vanishing conical deficit. In the ideal separable model, the neutrino luminosity is approximately $2.6$ times the ordinary Schwarzschild value, with a softer spectrum and enhanced emission near the poles. A semianalytical treatment including electroweak dressing, heavy--light mixing, and possible conversion into string-guided states yields a lower bound of $50\%$ on the bulk luminosity enhancement for two prescribed core profiles at $M\simeq10^{15}\,\mathrm{g}$. An idealized calculation for electrons and positrons gives a smaller enhancement of about $22\%$. Primary photons, in contrast, are unaffected at tree level in the neutral background with negligible conical deficit.
\end{abstract}
\maketitle
\section{Introduction}

Grand unified theories (GUTs) can give rise to topological
defects that retain information about symmetry breaking
at high energies, even after the heavy gauge and Higgs
fields have decoupled. The stability of these defects
depends on the topology of the vacuum manifold
\cite{Kibble1976,HKreview}. In $\mathrm{Spin}(10)$,
symmetry breaking through a tensor Higgs field can
preserve a discrete matter parity and allow the
formation of stable strings
\cite{KLS1982,KLSwalls,Martin,Micro}.
Cosmic string formation in unified symmetry-breaking
chains has been extensively investigated
\cite{Jeannerot2003,King2021,KingJHEP}.
The breaking considered here leaves a disconnected
stabilizer, whereas the unbroken Standard Model subgroup
in the ordinary direct breaking of minimal $SU(5)$ is
connected. Within $\mathrm{Spin}(10)$, a vacuum
expectation value in the spinorial $\mathbf{16}$ breaks
the conventional matter parity, while the
$\mathbf{126}$ can preserve it. For the present study,
the advantage of the latter realization is that it
fixes a nontrivial neutrino phase without requiring
the adjustment of a continuous flux parameter.

Discrete gauge symmetries can have observable
consequences even in regions where the local field
strength vanishes \cite{KraussWilczek,CPW}.
Through the Aharonov--Bohm (AB) effect \cite{AB},
matter interacts with a cosmic string through its
gauge holonomy \cite{AlfordWilczek,Scattering}.
For a Dirac field in a singular magnetic flux,
the exterior phase does not generally determine
the physical domain of the operator, which may depend
on the structure of the string core
\cite{Gerbert,Hagen1990,FewsterKay,Persson,BCF,BCFcorr}.
This distinction between local geometry and global
gauge properties also appears in studies of fermionic
vacuum polarization around magnetic cosmic strings
\cite{Spinelly} and of the Dirac spectrum on a sphere
pierced by a flux tube \cite{Sphere}.

Brennan, Grewal, and Yang \cite{Brennan2025} recently
revisited the enhancement of scattering by
Aharonov--Bohm strings in discrete gauge theories.
In the presence of a black hole, the gauge holonomy
can also modify the angular spectrum of fermions
and hence their transmission through the gravitational
potential barrier. Here we investigate the consequences
of this mechanism for Hawking radiation.

The Schwarzschild geometry with a conical deficit
due to a cosmic string was obtained in Ref.~\cite{Aryal}.
The existence of a resolved vortex piercing a black
hole was studied in the Abelian Higgs model
\cite{Hair}, and the topological constraints on
string splitting by black holes were discussed in
Ref.~\cite{Splitting}. The effects of the conical
geometry on Dirac perturbations have also been
investigated through quasinormal modes \cite{Sini}.
Another consequence of the presence of a string is
the transport of energy along it, as shown by
Frolov and Fursaev \cite{Mining} for string excitations.
In this work, we are concerned with the neutrino
flux escaping into the surrounding space and with
the possible transfer of energy from bulk neutrinos
to fermionic states guided by the string.

The spectrum of Hawking radiation \cite{Hawking}
depends on the transmission of the emitted particles
through the exterior potential, as described by the
greybody factors \cite{Page,Unruh}. For a recent
comprehensive review of greybody factors and their
role in black hole physics, see
Ref.~\cite{KonoplyaZhidenko2026}. The absorption
and scattering of massive fermions by Schwarzschild
black holes have been studied in
Refs.~\cite{Doran2005,Dolan2006}.
Enhanced emission associated with gauge flux has
also been considered in monopole sectors
\cite{Monopole}. A continuous cosmic string, however,
carries zero net magnetic flux through a sphere
that it enters and leaves. Its AB phase can still
modify the angular channels available to the
fermions. We investigate whether the half-flux
phase arising from grand unification can produce
a substantial change in Hawking emission even in
the absence of a significant conical deficit or
a net monopole charge.

We first show that the angular spectrum obtained
from the regularized magnetic flux tube contains
an exceptional bulk channel. This channel changes
the infrared transmission law and leads to an
enhancement of the neutrino luminosity in the
ideal separable model. We then examine the effects
of the finite electroweak core, fermion mass mixing,
and conversion into string-guided states.
The microscopic calculation is based on prescribed
core profiles rather than a self-consistent
gravitating vortex. A bound on the evolution error
of a comparison wave packet allows us to establish
a lower bound on the bulk luminosity without
computing the full scattering matrix. We also
derive the angular distribution of the emitted
energy in the ideal model and compare the neutrino
results with those obtained for charged leptons
and photons.

Throughout this work, we use units in which
$G=\hbar=c=1$, with $\rh=2M$, $f=1-\rh/r$,
and $T_H=1/(8\pi M)$, unless dimensions are
restored explicitly.

\section{Gauge holonomy and the resolved string}

Let $H$ denote the stabilizer of the Higgs vacuum in
the simply connected group $\mathrm{Spin}(10)$.
We consider a symmetry-breaking chain in which a
$\mathbf{126}$ (or its conjugate) preserves matter
parity,
\begin{equation}
 P_M=(-1)^{3(B-L)},\qquad \pi_0(H)=\mathbb Z_2.
\end{equation}
The Standard Model singlet with $|B-L|=2$ in the
$\mathbf{126}$ is even under $P_M$, while the singlet
with $|B-L|=1$ in the $\mathbf{16}$ is odd.
One possible breaking chain proceeds through
$SU(5)\times\mathbb Z_2$, followed by the usual
Standard Model and electroweak breaking stages,
with $P_M$ preserved throughout. We omit the central
identifications in this notation.

The connected low-energy subgroup $H_0$ consists
of the color and electromagnetic groups, up to the
usual central identifications. The homotopy exact
sequence gives
$\pi_1(\mathrm{Spin}(10)/H)\simeq\pi_0(H)$.
The holonomy of a loop linking a string in the
nontrivial class is therefore $P_M h_{\rm conn}$,
where $h_{\rm conn}\in H_0$
\cite{KLS1982,Martin,Micro}.
Since the physical light neutrino is colorless and
electrically neutral, $H_0$ acts trivially on it,
whereas $P_M$ acts as $-1$. This property is preserved
after electroweak symmetry breaking and heavy--light
mixing \cite{Micro,Current}. We thus have
\begin{equation}
 {\cal W}_\nu=-1,\qquad \alpha_\nu=\tfrac12\pmod 1,
 \label{eq:phase}
\end{equation}
where $\alpha$ is the signed dimensionless flux,
defined such that the linking phase is
$\exp(2\pi i\alpha)$. Matter parity and fermion parity
agree on the neutrino, although they need not agree
on other fields. The topology determines the phase
but leaves the detailed core profile and the integer
lift of the flux unspecified.

We adopt a neutral, unit-winding Abelian embedding
with electroweak $Z$ dressing and no additional
electromagnetic flux. For the active block and
orientation used in the angular calculation, the
dimensionless azimuthal connection is
$t=(3a+2b)/10$, where $a$ and $b$ are the GUT and
electroweak gauge profiles, respectively.
Outside the tube, $t=1/2$, and we identify
$\alpha=t$ in this block. Reversing the charge or
the string orientation changes the sign of $\alpha$
but leaves the Wilson phase unchanged.
Charged particles may also be sensitive to the
connected part of the holonomy.

Let $\rho=r\sin\theta$ be the cylindrical radius.
We take $R_G=10^{-16}\ {\rm GeV}^{-1}$ and
$L=10^{-2}\ {\rm GeV}^{-1}$ as the GUT and
electroweak core scales, respectively.
Our reference horizon radius is
$\rh=7.53\ {\rm GeV}^{-1}$ ($1.49$ fm),
corresponding to a black hole mass
$M\simeq 1.0\times10^{15}\,\mathrm{g}$ and a
Hawking temperature $T_H\simeq10.6$ MeV.
At this mass, $L/\rh\simeq1.33\times10^{-3}$.

We consider two prescribed core profiles.
Defining $s_d=\min(\rho/d,1)$ and
$S(s)=s^2(3-2s)$, the smooth gauge profiles are
$a=S(s_{R_G})$ and $b=S(s_L)$.
The corresponding GUT and electroweak Higgs
profiles are $F=2s_{R_G}-s_{R_G}^2$ and
$h=h_0+(1-h_0)S(s_L)$.
For the step model, we take
$a=F=\Theta(\rho-R_G)$, $b=\Theta(\rho-L)$,
and $h=h_0+(1-h_0)b$.
In both cases, $h_0=10^{-10}$.

The one-generation mass matrix in the phase-rotated
heavy and active basis is
\begin{equation}
 {\cal M}(\rho)=
 \begin{pmatrix}
 M_R F&m_D h\\
 m_D h&0
 \end{pmatrix}.
\end{equation}
With $M_R=2\,10^{14}\ {\rm GeV}$ and
$m_D=100\ {\rm GeV}$, the exterior light-neutrino
mass is $\ml=0.050$ eV.

For an ideal straight string piercing the black hole,
the angular part of the metric is
$r^2(d\theta^2+\eta^2\sin^2\theta\,d\phi^2)$,
where $\eta=1-4G\mu$ when units are restored
\cite{Aryal}.
Throughout the calculation we set $\eta=1$ while
retaining the gauge connection.
This approximation neglects the small conical
deficit and isolates the contribution of the gauge
holonomy. It does not imply that the tension of a
fixed microscopic GUT vortex can be varied
independently down to zero. The numerical bounds
are restricted to the prescribed core profiles,
without extrapolation to other string tensions
or Higgs potentials.

\section{Angular channels and physical pole conditions}

In a polar spin frame, the azimuthal labels $m$
are half-integers. After absorbing the factor
$\sqrt{\sin\theta}$ into the spinor, the exterior
angular operator in the negligible-deficit
approximation becomes
\begin{equation}
 D_m=-i\sigma_1\partial_\theta+
 \sigma_2\frac{m-\alpha}{\sin\theta}.
 \label{eq:angular}
\end{equation}
For $\alpha=1/2$, the coefficient of $\sigma_2$
vanishes in the exterior region of the $m=1/2$
sector. To examine the effect of the finite core,
we write the active two-spinor as
$U(\cos\beta,i\sin\beta)$.
In the northern cap, the angular coefficient is
$c=1/2-t(\rho)$. Here $c$ is a scalar and should
not be confused with the flavor matrix $C$
introduced in Appendix~\ref{app:packet}.
The regular solution satisfies
\begin{align}
 \beta'&=k-c\sin(2\beta)/\sin\theta, &
 (\log U)'&=c\cos(2\beta)/\sin\theta .
\end{align}

Near the north pole, regularity requires
$\beta\simeq k\theta/2$. Reflection exchanges
the spinor components at the south pole, so
the lowest branch satisfies
$\beta(\pi/2)=\pi/4$.
Outside the cap, we have $\beta'=k$.
It follows that $k\to1/2$ as $L/r\to0$.
For the step profile at $r=\rh$, we obtain
$k=0.500121$.

The regularity conditions at the two caps thus
determine the physical domain of the angular
operator before the thin-tube limit is taken.
This procedure avoids an arbitrary choice of
self-adjoint extension for the singular operator
\cite{Gerbert,Hagen1990,Persson,BCF,BCFcorr}.
Because the flux crosses the two poles with
opposite normal orientations, the net magnetic
flux through the sphere vanishes. A vanishing
net index, however, does not exclude paired
localized low modes.

For the separated magnetic tube, with the regular
branch selected by the caps, the bulk angular
spectrum at zero deficit is
\begin{equation}
 \boxed{|k_{mn}|=|m-\alpha|+\tfrac12+n.}
 \label{eq:angularspectrum}
\end{equation}
Here $m\in\mathbb Z+\tfrac12$, $n=0,1,\ldots$,
and we use the flux representatives
$|\alpha|\leq1/2$ appropriate to our chosen
profiles. Outside the critical sector, the
spectrum follows from the regular polar
solutions. At half flux, the critical sector
is determined by the complementary pole
conditions derived above.
An independent mathematical derivation of the
spherical magnetic-flux spectrum can be found
in Ref.~\cite{Sphere}.

The positive and negative half-integer values
of $m$ give rise to two towers with levels
$1-|\alpha|+N$ and $1+|\alpha|+N$, each
containing $N+1$ states at fixed $N$.
The resulting multiplicities per physical
helicity are given in Table~\ref{tab:towers}.
At half flux, the multiplicities follow the
sequence $1,3,5,\ldots$, as in a scalar angular
spectrum, although the underlying equation
is spinorial.

\begin{table}[!t]
\caption{Ideal bulk angular levels and
multiplicities for the two towers, with
$N=0,1,\ldots$. Coincident levels are combined
in the half-flux and zero-flux cases.}
\label{tab:towers}
\begin{ruledtabular}
\begin{tabular}{lcc}
Flux & $|k|$ & Multiplicity\\\hline
$0$ & $1+N$ & $2(N+1)$\\
$1/2$ & $1/2+N$ & $2N+1$\\
$0<|\alpha|<1/2$ & $1\pm|\alpha|+N$ &
$N+1$ per tower
\end{tabular}
\end{ruledtabular}
\end{table}

Equation~(\ref{eq:angularspectrum}) describes
the bulk spectrum of the separated problem.
The complete angular operator, which includes
Yukawa and Majorana terms, may also support
localized states outside this spectrum.
In the coupled problem, we follow a state
with large spectral weight near the exceptional
bulk branch.

For a normalized lifted angular test state $Y$,
the spectral theorem gives
$\mathrm{dist}(k,\mathrm{spec}\,K)
\leq\|(K-k)Y\|$.
At $r=\rh$, the finite-cap active roots are
$0.50012081$ and $0.50006255$ for the step
and smooth profiles, respectively.
Lifting the regular heavy component gives
upper bounds of $3.10\,10^{-5}$ and
$4.43\,10^{-10}$ on the corresponding
dimensionless residuals.
The angular data are supplied with the
numerical material.
These estimates establish spectral weight
near the exceptional branch at the reference
radius. The global power calculation presented
below also accounts for the radial derivatives
of the trial state.

\section{Transmission and Hawking flux}

At the reference black hole mass, the ratio
$\ml/T_H\simeq4.7\times10^{-9}$ justifies the
ultrarelativistic approximation for the separated
neutrino scattering problem. The neutrino mass
is retained in the microscopic treatment of
flavor mixing and asymptotic escape, since it
determines the extent of the guided tail.

For a massless separated mode, the radial
superpotential is $W=k\sqrt f/r$, with
$dr_*=dr/f$. Squaring the flux equations yields
the partner potentials $W^2\pm\partial_{r_*}W$.
Matching the ingoing solution to the exterior
Bessel wave in the region
$M\ll r\ll\omega^{-1}$ gives
\begin{equation}
 \Gamma_k\sim\frac{4\pi(M\omega)^{2k}}
 {2^{4k}\Gamma_{\rm E}(k+1/2)^2}.
 \label{eq:IR}
\end{equation}
The conventional channel obeys the quadratic
law $\Gamma_1\sim(M\omega)^2$, in agreement
with the standard low-frequency absorption
result for massless fermions \cite{Unruh}.
For the exceptional channel, we instead obtain
$\Gamma_{1/2}\sim\pi M\omega$.
The linear dependence increases the transmission
of low-energy neutrinos. To determine the total
emitted power, however, we must calculate the
transmission throughout the thermally populated
frequency range. For a nonzero neutrino mass,
the continuum has a threshold, and the massless
infrared expressions apply within the relativistic
window $\ml\ll\omega\ll M^{-1}$.

\begin{figure*}[!t]
\includegraphics[width=.89\textwidth]{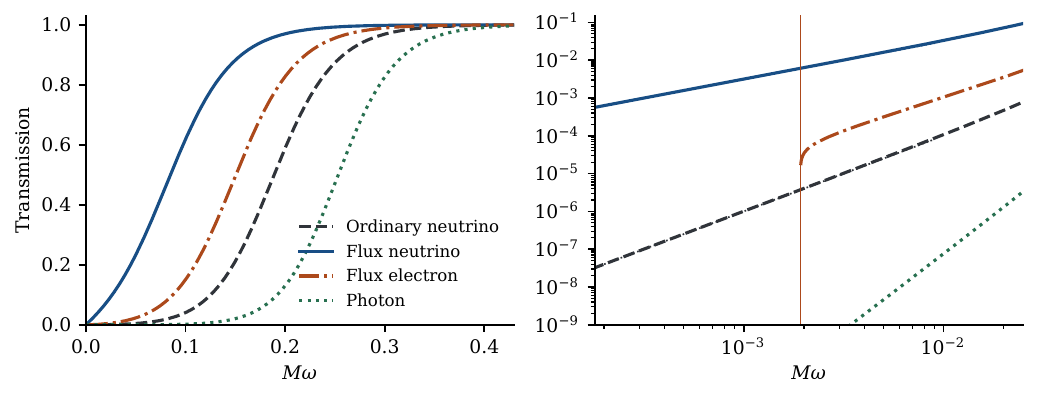}
\caption{Flux-normalized transmission coefficients
for the lowest angular channels. The electron
curve is obtained by averaging over the two
parity signs at fixed $|k|$. The infrared panel
shows the leading neutrino transmission laws
(fine dotted lines) and the electron mass
threshold (vertical line). The photon transmission
corresponds to $\ell=1$. The curves connect
the computed values.}
\end{figure*}

Introducing the dimensionless frequency $x=M\omega$,
we write the spectral power per physical spin
state as
\begin{equation}
 \frac{d(M^2P)}{dx}=\frac{x}{2\pi}
 \sum_k\frac{d_k\Gamma_k}{e^{8\pi x}+1}.
 \label{eq:power}
\end{equation}
Omitting the factor $x$ in the numerator gives
the particle number spectrum $d(M\dot N)/dx$.

For a single relativistic Majorana mass eigenstate,
the total emission includes both helicities.
In the Nambu basis, positive-energy modes are
counted once, while their negative-energy
charge-conjugate partners implement the canonical
reality constraint. The conjugate physical
helicity has the opposite azimuthal charge and
the opposite critical value of $m$. Its exterior
angular coefficient therefore vanishes as well.
By conjugation, the same lower-bound comparison
applies to both helicities. The heavy-flavor
contribution to the horizon normalization is
$O((m_D/M_R)^2)$.

\begin{table}[!t]
\caption{Power, particle emission rate, and mean
energy for massless neutrinos in the separated
model, per helicity.}
\begin{ruledtabular}
\begin{tabular}{lcc}
 & Schwarzschild & Half flux\\\hline
$10^5 M^2P$ & 4.09166 & 10.5855\\
$10^4 M\dot N$ & 2.43 & 10.96\\
$M\langle\omega\rangle$ & 0.16849 & 0.09660
\end{tabular}
\end{ruledtabular}
\end{table}

\begin{figure}[!t]
\includegraphics[width=\columnwidth]{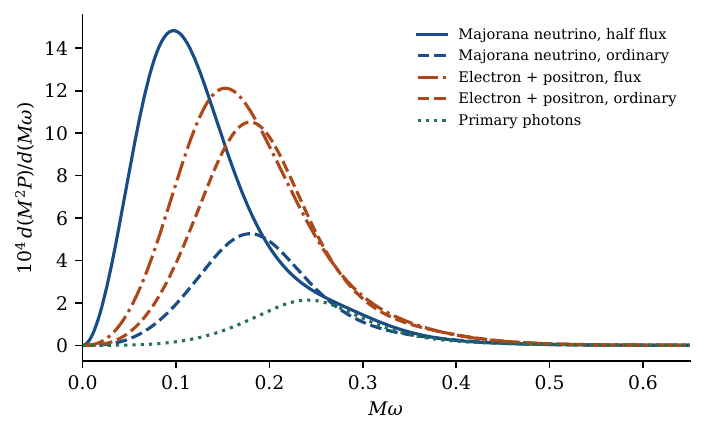}
\caption{Spectral power of the primary Hawking
radiation as a function of $M\omega$ at the
reference black hole mass. The curves for a
single Majorana mass eigenstate include both
helicities. The charged lepton curves include
both charges and both spin states, while the
photon curve includes both polarizations.
All curves correspond to the ideal separated
problems.}
\label{fig:power}
\end{figure}

The exceptional channel contributes $91.48\%$
of the total power in the ideal half-flux model.
Summation over the full bulk angular towers
gives a factor of $2.587$ in the emitted power
and $4.513$ in the particle emission rate.
Since the number rate increases more than the
power, the mean energy of the emitted neutrinos
decreases, as shown in the table.
These enhancement factors result from integration
over the spectrum and summation over the angular
channels, rather than from a comparison of
individual greybody factors.
In Fig.~\ref{fig:power}, we include the physical
multiplicities of each particle species instead
of using the per-helicity normalization.

\section{Microscopic conversion and a lower bound on escape}

Fermionic states trapped in string cores are well
known from studies of superconducting strings and
vortex index theory \cite{Witten,WeinbergIndex}.
In the GUT considered here, the electroweak
transition modifies the fermionic spectrum
\cite{Current}. The surviving transverse bound
state may affect the bulk emission predicted
by the separated model.
Its active tail extends over a distance
$q^{-1}\simeq3.95\,\mu{\rm m}$, much larger than
the horizon radius $\rh\simeq1.49$ fm.
For an infinite, uniform string in flat spacetime,
longitudinal translational invariance forbids
elastic on-shell capture at fixed longitudinal
momentum. This invariance is broken by the
black hole geometry. Neither a local angular
gap nor a small core radius is therefore
sufficient to control scattering into the
extended bound state.

To estimate the effect of this conversion,
we compare the exact solution $\Psi$ generated
by horizon incidence with a regular comparison
packet $\Phi$. The transmitted part of the
comparison packet propagates outwards within
an angular band away from the string axis,
while its reflected part returns to the horizon.
Defining
$\epsilon=\int dt\,\|(i\partial_t-H)\Phi(t)\|$,
unitarity gives
\begin{equation}
 \limsup_{t\to\infty}\|\Psi(t)-\Phi(t)\|\leq\epsilon .
 \label{eq:duh}
\end{equation}
The trial state includes both heavy and light
fields and depends on $r$ through the caps.
The residual accounts for angular deformation,
the radial variation of the caps, mass terms,
and matching to an outgoing massive solution.
Equation~(\ref{eq:duh}) thus bounds the
thermally integrated error, even if mixing
becomes resonant at a particular frequency.
The construction is described in
Appendix~\ref{app:packet}.

The distinction between bulk and guided
propagation must be made asymptotically.
At the matching radius $R=6\,10^6\rh$,
the angular exclusion of
$\theta_{\min}=0.0006$ does not yet remove
the entire guided tail.
For outgoing packets with positive minimum
group speed, propagation at fixed angle gives
$\rho\gtrsim r\sin\theta_{\min}\to\infty$.
The transverse norm squared of a normalized
guided mode above $\rho_0$ is asymptotically
proportional to $\exp(-2q\rho_0)$.
By the Cauchy--Schwarz inequality, the overlap
with the outgoing packet is bounded by the
square root of this tail norm, together with
the vanishing norm of the packet at bounded $r$.
We may first take $t\to\infty$ at fixed $\rho_0$
and then let $\rho_0\to\infty$.
The distance corresponding to one amplitude
e-fold along the limiting ray is
$1/(q\sin\theta_{\min})\simeq4.4\,10^{12}\rh$.
Bulk escape can therefore be established
without identifying the entire flux within
the angular window at $R$ as bulk radiation.

The comparison yields a lower bound of
$B=0.674$ on the outgoing bulk norm.
Using $M^2P_u=1/(1536\pi)$ and the thermal
normalization described in
Appendix~\ref{app:packet}, we obtain the
following bound on the physical power per
helicity:
\begin{equation}
 M^2P_{\rm bulk}\geq (B-\epsilon)^2/(1536\pi).
 \label{eq:bound}
\end{equation}
With the conservative norm allowances
$0.126$ for the step profile and $0.103$
for the smooth profile, the resulting
lower bounds are
$M^2P_{\rm bulk}\geq6.2232\,10^{-5}$
and $6.7566\,10^{-5}$, respectively,
rounded down.
These values correspond to at least
1.5209 and 1.6513 times the ordinary
Schwarzschild power.

The bounds are semianalytical and rely on
ordinary numerical quadrature.
The observed grid dependence and the
conservative numerical allowances are
documented in Appendix~\ref{app:packet}.
The inequalities have not been certified
by interval arithmetic.
A norm error of approximately 0.230
would remove the guarantee of any
enhancement, while an error of about
0.130 would remove the guarantee of a
50\% increase.
The existence of enhanced emission is
therefore established with a larger
margin than the specific 50\% threshold,
particularly for the step profile.

\begin{figure}[!t]
\includegraphics[width=\columnwidth]{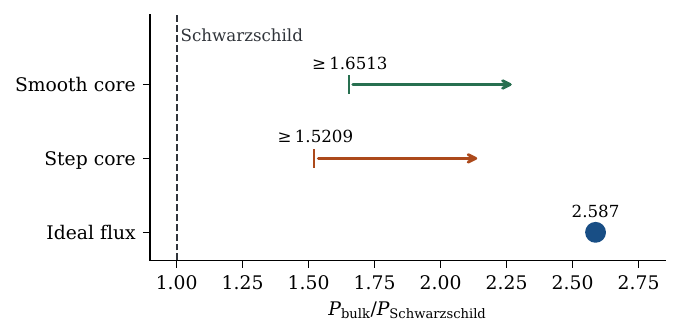}
\caption{Bulk neutrino power per helicity relative
to ordinary Schwarzschild emission. The vertical
dashed line denotes the ordinary reference power,
and the arrows indicate the lower bounds for
the two prescribed core profiles. The isolated
point represents the prediction of the ideal
model.}
\end{figure}

For the horizon channel considered here,
the asymptotic guided norm generated within
the spectral window is at most $\epsilon$.
Allowing complete conversion of the
complementary thermal weight gives
$M^2P_{\rm guided}\leq3.052\,10^{-5}$
and $2.943\,10^{-5}$ for the step and smooth
profiles, respectively.
The auxiliary reflected packet is already
included in Eq.~(\ref{eq:duh}), and its
finite norm cannot be attributed to
guided propagation.
Other horizon channels may excite string
radiation directly, but their emission
rates are not required to establish the
lower bound on bulk power.

\section{Polar distribution of bulk energy}

For an outgoing massless mode at large radius,
the time-averaged energy flux $-T^r{}_t$ is
given by $\omega$ times the outgoing radial
current. Projection onto the radial Weyl
eigenspace selects one of the components of
$(\cos(\theta/2),i\sin(\theta/2))$.
Restoring the spinor measure, we obtain the
normalized energy distribution per unit solid
angle in the exceptional channel,
\begin{equation}
 p_\xi(\theta)=
 \frac{1+\xi\cos\theta}{2\pi^2\sin\theta},
 \qquad \xi=\pm1 .
\end{equation}

Although an oriented state may favor one pole,
the fraction of power emitted within two
opposite polar cones of half-opening angle
$\theta_0$ is $2\theta_0/\pi$, independently
of the relative weights of the two orientations.
For isotropic emission, the corresponding
fraction is $1-\cos\theta_0$.

For $\theta_0=10^\circ$, the two cones contain
$1/9$ of the power carried by the exceptional
channel. Since the contributions from the
remaining channels are nonnegative, at least
10.16\% of the total power in the ideal
half-flux model is emitted within these cones.
The corresponding fraction for isotropic
emission is only 1.52\%.

As the opening angle decreases to zero, the
power contained within the cones also vanishes.
The polar concentration thus describes a bulk
scattering state rather than a delta-function
energy flux along the string.
The angular distribution derived here applies
to the separated model. The microscopic lower
bound on the total bulk power does not, by
itself, determine its angular distribution.

\begin{figure}[!t]
\includegraphics[width=\columnwidth]{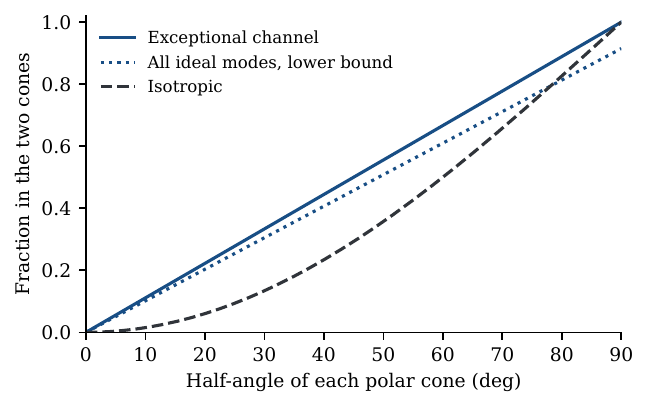}
\caption{Fraction of the emitted energy contained
within two opposite polar cones as a function
of their half-opening angle. The dotted curve
includes only the guaranteed contribution of
the exceptional channel to the total power in
the ideal model.}
\end{figure}

\section{Charged leptons and primary photons}

\subsection{Electron and positron}

For the orientation adopted for the electron,
the contributions of the $X$ flux to the left-
and right-handed components are $-3/10$ and
$-1/10$, respectively. The contribution from
the $Z$ field is $-(2/5)(T_3-Q\sin^2\theta_W)$,
with $Q=-1$, $T_{3L}=-1/2$ and $T_{3R}=0$.
We thus obtain
\begin{align}
 \alpha_{eL}&=-3/10-(2/5)(-1/2+\sin^2\theta_W),\\
 \alpha_{eR}&=-1/10-(2/5)\sin^2\theta_W=\alpha_{eL}.
\end{align}
Taking $\sin^2\theta_W=0.231$, we find
$\alpha_{eL}=\alpha_{eR}=-0.1924$.
The positron has the opposite phase.
Unlike the neutrino phase, the electron phase
cannot be determined from matter parity alone.
Its value here depends on the neutral Higgs
winding and the absence of additional
electromagnetic flux.

The lowest ideal angular eigenvalue,
$|k|=0.8076$, can be checked numerically by
imposing regularity at the poles.
For the shooting calculation, we reverse the
signed azimuthal labels without changing $|k|$.
Integrating the regular solution from the north
cap to the reflection condition at the equator,
with $c=1/2-c_a a-c_b b$, gives $0.8075985$
and $0.8076010$ for the left- and right-handed
components, respectively, for step gauge caps
at $\rh$. With independent Gaussian gauge caps,
we obtain $0.8075986$ and $0.8076010$.
The corresponding pairs $(c_a,c_b)$ are
$(0.3,-0.1076)$ and $(0.1,0.0924)$ for the two
chiralities. These calculations treat the
massless angular equations separately.
In the actual string core, the electron Yukawa
term couples the two chiralities.

For a constant electron mass, the standard
massive Dirac scattering problem
\cite{Unruh,Doran2005,Dolan2006} can be extended
to the flux-shifted angular channels.
Introducing $y=r/\rh$, $s=r_*/\rh$,
$e=\rh\omega$, and $\mu=\rh m_e$, we write
the exterior radial system as
\begin{align}
 \partial_s u&=-Wu+(e+\mu\sqrt f)v,\\
 \partial_s v&=(\mu\sqrt f-e)u+Wv,\qquad W=k\sqrt f/y .
\end{align}
The current $\mathrm{Im}(u^*v)$ is conserved.
The horizon data $(1,-i)$ carry unit incident
flux in magnitude. Matching the solution to
the incoming asymptotic coefficient $A$
at infinity gives
$\Gamma=(e+\mu)/(p|A|^2)$, where
$p=\sqrt{e^2-\mu^2}$.
At a finite outer radius, the local wave
number and eigenvector are used in this
expression.

For an unpolarized Dirac field, we obtain
the emission rate per spin state by averaging
over $+k$ and $-k$ at fixed $|k|$.
We then sum over the two angular towers and
multiply the result by four to account for
both spin states and both charges.
The emission spectrum has a threshold
at $\omega=m_e$.

For $m_e/T_H=0.511/10.6$, integration of
the spectrum gives a power 1.2233 times
the conventional massive Schwarzschild
value and a particle emission rate 1.395
times the corresponding reference rate.
The mean energy decreases from $0.16850/M$
to $0.14773/M$.

To estimate the effect of the microscopic
core, we note that the multiplication
operator $m_e(h-1)$ is confined to the caps
and has norm bounded by $m_e$.
For a normalized angular state, its norm
in horizon units is at most
$\mu\sqrt{\Pr(\rho<L)}$, with
$\mu\simeq0.00384$.
This estimate bounds the instantaneous
source but does not constrain the accumulated
conversion during propagation, particularly
near the mass threshold.
An index or the absence of an exact zero
mode \cite{Micro,WeinbergIndex} does not
exclude massive guided states.
The charged-lepton enhancement factors
therefore apply only to the ideal separated
model. We have not established an escape
bound analogous to that obtained for
neutrinos.

\subsection{Electromagnetic control}

For a neutral Higgs background with vanishing
charged gauge fields, the quadratic Higgs
term in the Cartan sector is
$v_{\rm EW}^2h^2(\rho)(g W^3-g'B_Y)^2/8$,
where $v_{\rm EW}$ is the electroweak vacuum
scale and $h$ is the dimensionless profile
defined above.

In the low-energy neutral electroweak sector,
the Weinberg rotation defines the massive
field $Z=(gW^3-g'B_Y)/\sqrt{g^2+g'^2}$
and the orthogonal photon field $A$.
Only the $Z$ field enters the Higgs mass term.
Since the rotation is independent of position,
no gradient mixing arises from the kinetic
terms.
The neutral background generators commute,
and electromagnetic charge conservation
precludes bilinear mixing between neutral
and charged fluctuations about the prescribed
configuration.

This argument assumes canonical gauge
kinetic terms, a neutral Higgs orientation,
the absence of charged condensates and
sources, and tree-level propagation in
a fixed geometry.

Under these assumptions, the two transverse
Maxwell polarizations obey the usual
Schwarzschild scattering equation with
potential $f\ell(\ell+1)/r^2$, $\ell\geq1$.
Using the Bose occupation factor in
Eq.~(\ref{eq:power}), we obtain
$M^2P_\gamma=3.36\,10^{-5}$ for both
polarizations, in agreement with
Page \cite{Page}.

In the negligible-deficit approximation,
the ratio of neutrino to primary photon
luminosity therefore changes by the same
factor as the neutrino luminosity.
Loop corrections, secondary photon
production, and plasma effects are not
included in this calculation.
The treatment of secondary spectra and
black hole population constraints requires
additional physics
\cite{MacGibbon1990,Carr2021}.

\section{Conclusion}

The results of this work establish a connection between
grand unification and black hole evaporation through the
gauge topology of cosmic strings. In the $\mathrm{Spin}(10)$
realization considered here, the residual matter parity
fixes the neutrino Wilson phase to $-1$. The resulting
angular spectrum contains an exceptional bulk channel
with $|k|=1/2$, which changes the low-frequency greybody
factor from quadratic to linear in $M\omega$.
Consequently, the string can substantially enhance
Hawking emission without appreciably modifying the
spacetime geometry. Neither a net monopole charge nor
a change in the Hawking temperature is required.

In the ideal separated model, the neutrino luminosity
increases by a factor of $2.587$. The emitted neutrinos
have a lower mean energy and exhibit a pronounced
concentration around the string axis. More importantly,
the luminosity enhancement survives when the finite
electroweak core, heavy--light mixing, reflection and
conversion into string-guided states are taken into
account. For the two prescribed core profiles, our
semianalytical estimates yield lower bounds of $1.5209$
and $1.6513$ on the ratio of the bulk neutrino luminosity
to its ordinary Schwarzschild value.
The ideal enhancement factor of $2.587$ is neither an
upper bound nor an exact prediction for the coupled
microscopic problem. Its precise luminosity, energy
spectrum and angular distribution remain to be
determined.

The extension to charged leptons illustrates the
dependence of the effect on the gauge representation
and the connected part of the holonomy. Although
the electron and positron results are still restricted
to the ideal separated model, they suggest that the
presence of a GUT string can modify the relative
abundances of particles in the Hawking spectrum.
Primary photons, on the other hand, retain their
ordinary Schwarzschild luminosity at tree level
in the negligible-deficit approximation.

Additional radiation channels must be included in a
complete description of black hole evaporation.
For comparison, Frolov and Fursaev \cite{Mining}
obtained a power
$M^2P\simeq 2(1.62)/(7680\pi)\simeq1.34\times10^{-4}$
for the two transverse string oscillation polarizations
on one exterior segment of a thin static string.
This value is comparable to the bulk neutrino power
found here for one Majorana species, including both
physical helicities. The two mechanisms are physically
distinct, and their combined contribution to the
evaporation rate deserves further investigation.
Our calculation does not determine the resulting change
in the total black hole lifetime.

Primordial black holes attached to cosmic string
networks provide a possible setting for the mechanism
studied here \cite{VLG}. Its observational relevance
will depend on the abundance of these configurations,
the string tension and the underlying symmetry-breaking
chain
\cite{Carr2021,PlanckStrings,LIGOStrings,King2021,KingJHEP}.
A quantitative prediction would also require a
self-consistent Einstein--Yang--Mills--Higgs background
and the inclusion of three-generation neutrino mixing.
Our estimates concern two prescribed core profiles of a
continuous, straight, unit-winding Abelian string at
a reference black hole mass of order $10^{15}$ g.
Current constraints on $G\mu$ do not uniquely determine
the abundance of black holes threaded by such strings.
The selective enhancement of neutrino emission may also
leave an imprint on the diffuse cosmological neutrino
background produced by primordial black holes attached
to cosmic string networks.

The remarkable feature of this mechanism is that the
heavy fields associated with grand unification need
not be thermally excited for their gauge topology to
affect Hawking radiation. Their discrete remnant is
sufficient to modify the propagation of light fermions.
Black hole evaporation can thus retain information
about symmetry breaking at energies many orders of
magnitude above the Hawking temperature.

\section*{Acknowledgments}
CRM acknowledges partial financial support from Conselho Nacional de
Desenvolvimento Cient\'{i}fico e Tecnol\'ogico (CNPq), Grant No.
301122/2025-3.

\section*{Data Availability}

The numerical data and computational codes supporting the findings of this study are available from the
corresponding author upon reasonable request.

\section*{AI use disclosure}
ChatGPT (OpenAI, including the Work/Astra research workflow and GPT-6.2 for the final editorial audit) and Claude (Anthropic, Opus 5.5) were used to assist with analytical derivations, numerical code development, data analysis, independent cross-checks, literature synthesis, and manuscript preparation. The author conceived and directed the research, defined its scientific objectives and scope, and supervised the verification procedures. The analytical and numerical validation methods are described in the manuscript and accompanying computational materials. The author takes full responsibility for the scientific accuracy, originality, interpretation, conclusions, and final content of this work.

\appendix

\section{Infrared matching and transverse normalization}

With unit horizon flux, the growing zero-frequency
radial combination satisfies
$Z_0=\exp[k\int_{\rh}^r dr/(r\sqrt f)]
=[(1+\sqrt f)/(1-\sqrt f)]^k$.
At large radius, it approaches $(2r/M)^k$.
Introducing $z=\omega r$, the exterior equation
has potential $k(k-1)/r^2$ and the matched
solution is $C\sqrt{z}J_{k-1/2}(z)$, with
\begin{equation}
 C=2^{k-1/2}\Gamma_{\rm E}(k+1/2)(2/M\omega)^k .
\end{equation}
The modulus of the incident amplitude is
$|C|/\sqrt{2\pi}$.
The decaying partner determines the subleading
solution, which is logarithmic in the critical
Bessel channel. Matching the growing coefficient
then gives Eq.~(\ref{eq:IR}).
The Coulomb-type asymptotic phases do not affect
the leading flux normalization.

For the flat transverse state, we group the
radial components as $U=(\chi_1,\zeta_1)$ and
$V=(\chi_2,\zeta_2)$, following the conventions
of Ref.~\cite{Current}.
With the measure $\rho\,d\rho$, the equations
reduce to $QU=-m_bV$ and $Q^\dagger V=-m_bU$,
where
\begin{equation}
 Q=\partial_\rho+\rho^{-1}{\rm diag}(a/2,1-t)+{\cal M}.
\end{equation}
Regularity and normalizability eliminate the
boundary term, so the two branch norms are
equal for $m_b\ne0$.

At leading order, the separately normalized
heavy envelope $H$ is proportional to
$\exp[-\int(M_RF+a/(2\rho))d\rho]$.
The separately normalized light tail is
$V_\ell=(2q/\rho)^{1/2}e^{-q(\rho-L)}$ for
$\rho>L$, where $q=(\ml^2-m_b^2)^{1/2}$.
Inside the core, it is continued as
$(2q/L)^{1/2}\exp[\int_\rho^L t(v)dv/v]$.
Projection onto $H$ gives the leading splitting
$|m_b|\simeq|\int \rho\,d\rho\, H m_D h V_\ell|$.

The small parameters of this approximation
are $\ml L\simeq5\,10^{-13}$ and
$m_D/M_R=5\,10^{-13}$.
The resulting masses are $3.20\,10^{-14}$ eV
for the step profile and $3.77\,10^{-14}$ eV
for the smooth core.
In the longitudinal rest frame, approximately
half of the total norm resides in the active
tail. A longitudinal boost changes the
chiral weights.

\section{Construction of the escape bound}
\label{app:packet}

After rescaling the spinor by
$rf^{1/4}\sqrt{\sin\theta}$, we write the
Hamiltonian as $H=-iA\partial_{r_*}+\sqrt f K/r$,
where $A=\tau_3\sigma_3$.
In a critical axial sector, the two diagonal
blocks of $K$ are $D(C)$ and $-D(-C)$, with
off-diagonal block $r{\cal M}$, where
$D(C)=-i\sigma_1\partial_\theta+\sigma_2 C/\sin\theta$
and
\begin{equation}
 C={\rm diag}(-(1-a)/2,\ 1/2-t).
\end{equation}
The matrices $\sigma_i$ act on polar spin,
while $\tau_i$ act on the doubled Weyl blocks.
The opposite azimuthal phases of the heavy
and active components absorb the winding of
the Majorana mass.
Reflection interchanges the polar components
and expresses the north and south regularity
conditions in the same basis.

For a finite core, we adopt the regular
Dirac domain, impose continuity at step
interfaces, and use the unitary time evolution
of the exterior in the tortoise coordinate.
The comparison packet is regular in this
domain, and its residual is integrable in time.
Pulling the packet back with the exact
evolution gives a Cauchy limit at past infinity
by Cook's argument.
Duhamel's inequality therefore applies with
the same incident data, since the angular and
massive terms vanish towards the past horizon.

For a stationary scatterer, the squared norm
of a flux packet is given by the energy
integral of its squared spectral amplitude,
with no cross terms between distinct
frequencies.
We choose the incident spectral amplitude
\begin{equation}
 a(e)=w(e)\sqrt{192e/(e^{4\pi e}+1)}.
\end{equation}
The window vanishes below 0.035 and above 1.10.
It has sine-squared ramps over $[0.035,0.075]$
and $[0.95,1.10]$, with a unit plateau between
them.
The windowed weight is 0.8686092, whereas
the unwindowed weight is unity.
Combining $d\omega/(2\pi)$ with the energy
$\omega$ and using $\rh=2M$, we obtain
$M^2P_u=1/(1536\pi)$.

At each $e$, the bulk thermal trace is a
positive sum over independent incident
horizon states of
$\|\Pi_{\rm bulk}t(e)v_i\|^2$, where $t$
denotes the map to outgoing asymptotic
channels.
Any unit incident vector provides a lower
bound on this sum.
Together with $w^2\leq1$, this establishes
the relation between the packet norm and
the power bound in Eq.~(\ref{eq:bound}).

For the interior comparison state, we
multiply the exceptional spinor by
$U_0=\exp[-\int_\rho^L c(v)dv/v]$ inside
$L$ and by unity outside, and then normalize
the resulting state.
Its logarithmic angular derivative is
$c\cot\theta$.
After normalization, its radial derivative
at fixed angle is proportional to
$(c-\langle c\rangle)$.
The angular deformation and the radial
dependence of the trial domain are controlled
by estimates based on
$\|cY\|\leq C_0/\sqrt y$, with
$C_0=0.00494$ or 0.00296.

For the smooth core, the heavy component
is obtained by multiplying the active spinor
by $-zj h$, where $z=m_D/M_R$ and
$j=\min(1,\rho/R_G)$.
For the step profile, $h$ in this lift is
replaced by $P=S-iTB_m S'/M_R$, with
$T=\tau_3\sigma_1$ and $B_m=\tau_1$.
The smoothing is performed in the proper
angular coordinate $u=r\theta$, using the
kernel $(M_R/2)e^{-M_R|u|}$.
The resulting layer satisfies
$-iTP'+M_R B_mP=M_R B_m h$.
The two eigenvalues of $P$ are one-sided
exponential averages.
This construction accommodates the
discontinuous physical Higgs profile while
keeping the comparison spinor continuous.

We integrate the ideal auxiliary radial
equation and its energy derivative up to
$y_A=400$, with $W=\sqrt{f}/(2y)$.
After factoring out the outgoing phase,
the equations become $u'=-iWv$ and
$v'=iWu-2iev$ in $s$.
The continuation $(1,W/(2e))$ leaves
residual terms of size $W^2/(2e)$ and
$|\partial_s W|/(2e)$.
Their sum is bounded by $0.40/(ey^2)$
for $y\ge400$.

At $R$, we interpolate over $[R,2R]$ to
a massive outgoing comparison state on
angles outside both polar regions.
For the outer state,
$p=\sqrt{e^2-(\rh\ml)^2f}$, and its phase
is obtained by integrating $p\,ds$.
The small opposite-velocity component
is obtained by applying
$(bD+mB_m)/(e+p)$ to the leading state,
where $b=\sqrt f/y$, $m=\rh\ml\sqrt f$,
and $D=-iT\partial_\theta$.
The residual decays as $y^{-2}$.

We introduce a symmetric angular window
starting at $0.1\vartheta$, with a
sine-squared rise over $\vartheta=0.006$.
For the ideal angular measure, direct
integration of the two ramps gives the
following bounds on the norms of the
first and second angular derivatives:
\begin{align}
 d_1&=1/2+0.89/\sqrt{\vartheta},\\
 d_2&=1/4+0.90/\sqrt{\vartheta}+2.79/\vartheta^{3/2}.
\end{align}
The derivative norms of the window alone
are $\sqrt{\pi}/(2\sqrt{\vartheta})$ and
$\pi^{3/2}/(2\vartheta^{3/2})$.
The unwindowed angular functions contribute
factors $1/2$ and $1/4$.
The retained squared norm is
$1-2(0.725)\vartheta/\pi$.

For each radial shell, with spectral
residual $F$, we define
$I_0=\int ds\,de\,|F|^2$ and
$I_1=\int ds\,de\,|(\partial_e-it_c)F|^2$.
Applying the Cauchy--Schwarz inequality
in time with weight $1+(t-t_c)^2/\tau^2$,
followed by Plancherel's theorem and
minimization over $\tau$, gives the
shell contribution
$\sqrt{2\pi}(I_0I_1)^{1/4}$.
Summation over the shells bounds the full
time integral.

The exterior grid extends to $10^9 R$,
with a summable inverse-radius remainder.
The calculation retains the frequency
dependence of both the radial solution
and its normalization.
The source terms and quadrature grids
are included with the numerical data.

\begin{table}
\caption{Contributions to the norm error
for $481$ frequencies. The displayed
entries are rounded. Equation~(\ref{eq:bound})
uses the allowances given in the last row.}
\begin{ruledtabular}
\begin{tabular}{lcc}
 & Step & Smooth\\\hline
Interior & .046667 & .027962\\
Continuation & .017660 & .013826\\
Interpolation & .051125 & .051125\\
Exterior & .003614 & .003614\\
Total & .119066 & .096527\\
Allowance & .126 & .103
\end{tabular}
\end{ruledtabular}
\end{table}

Halving the radial step from .025 to .0125
and increasing the energy grid from 241
to 481 points changes the totals by less
than $3\,10^{-5}$.
With the final coefficients, a further
refinement to 961 points and a radial
step of .00625 gives .11892276 and .09644088.
The final calculation uses $2.1\,10^{-7}$
for the step layer motion coefficient
and $4\,10^{-15}$ for the outer
mass-dispersion allowance.
The common transmitted norm before
rounding down is 0.675642.
These checks quantify the sensitivity
to grid refinement.
The computation uses ordinary
floating-point arithmetic.

\section{Radial spectra and data}

The spectra shown in the figures were
obtained by fourth-order radial integration,
with horizon normalization and finite-radius
flux matching.
For each species, the numerical mesh
combines a logarithmic low-momentum grid
with a linear grid extending to
$\rh p_{\rm phys}=1.8$.
Six levels per tower are sufficient at
the displayed resolution.

For massive particles, the energy
integration uses $de=(p/e)dp$.
The number rate includes the additional
factor $1/e$ in horizon units.
For photons, the initial data for the
field and its tortoise derivative are
$(1,-ie)$, and the incident flux is
proportional to $p|A|^2$.

The reference spectra give
$M^2P=4.0917\,10^{-5}$ per ordinary
massless fermion state and
$1.6819\,10^{-5}$ per photon polarization.
The curves in the figures are obtained
by joining the computed values with
line segments.

AI-assisted derivation and numerical
implementation were used in developing
the research methods; see the AI use
disclosure.
The numerical supplement includes the
individual signed transmissions, integrals,
angular tests, residual components, and
plotting code.

The finite-step integrator introduces
a small flux-normalization drift in
channels whose transmission is nearly
unity.
The largest value in the tabulated
data exceeds unity by $5.6\times10^{-6}$.
As a numerical check, we replaced only
these values by unity.
The resulting relative change in each
integrated power was less than
$8\times10^{-11}$.
We retain the original data, since
this effect is negligible at the
precision used in the text.

\bibliography{referencesGUT}
\end{document}